\documentclass[10pt,conference]{IEEEtran}
\usepackage{amsmath,amssymb}
\usepackage{algorithmic}
\usepackage{graphicx}
\usepackage{textcomp}
\usepackage{listings}
\usepackage{framed}
\usepackage{stfloats}
\usepackage{tabularx}
\usepackage[table]{xcolor}
\usepackage{array}
\usepackage[hidelinks]{hyperref}
\usepackage{balance}  
\usepackage{cite}
\usepackage{caption}

\usepackage[most]{tcolorbox}
\definecolor{hdr}{HTML}{1C2541}
\definecolor{boxgray}{HTML}{EEF0F3}
\definecolor{accentA}{HTML}{2C4770}
\definecolor{accentB}{HTML}{2D5A27}
\definecolor{accentR}{HTML}{8B3A3A}

\newcolumntype{L}[1]{>{\raggedright\arraybackslash}p{#1}}

\newtcolorbox{keybox}[1][hdr]{colback=boxgray,colframe=#1,boxrule=0pt,leftrule=3.5pt,
  arc=1pt,left=6pt,right=6pt,top=4pt,bottom=4pt,boxsep=2pt}

\title{Do Causal-Inspired Optimizers Improve Optimization Quality and Consistency? A Negative Result in Software Optimization}

\author{\IEEEauthorblockN{Amirali Rayegan}
\IEEEauthorblockA{\textit{North Carolina State University} \\
Raleigh, North Carolina, USA \\
arayega@ncsu.edu}
\and
\IEEEauthorblockN{Lunxiao Li}
\IEEEauthorblockA{\textit{North Carolina State University} \\
Raleigh, North Carolina, USA \\
lli66@ncsu.edu}
\and
\IEEEauthorblockN{Tim Menzies}
\IEEEauthorblockA{\textit{North Carolina State University} \\
Raleigh, North Carolina, USA \\
tjmenzie@ncsu.edu}
}

\begin{document}
\maketitle
\pagestyle{plain}

\begin{abstract}
Software maintenance and evolution increasingly rely on data-driven optimization models to guide decisions, improve system performance, and identify actionable changes. Many of these models rely on statistical correlations that may be unstable under small changes in training data. As seen in prior work on the EZR tool, this instability can produce inconsistent recommendations and explanations, raising concerns about their reliability in evolving software systems. For maintainers, unstable optimization models undermine trust and may fail to generalize across software releases. Potentially, causal reasoning offers a potential remedy by distinguishing meaningful relationships from spurious associations, but whether its additional complexity improves optimization outcomes remains unclear.

To test this, we tried to improve  EZR's instabilities with conditional-dependence-based confounder filtering (CF) and an alternative causal-inspired tree-building workflow (CS). We compare four treatments across 127 MOOT datasets, four labeling budgets, and 20 repeated runs, measuring optimization error, variation across runs, and runtime. The causal-extended workflow requires 7.39--11.89 times EZR's aggregate runtime across the evaluated budgets.

Contrary to our expectations,
CF usually leaves reported outcomes unchanged and more often worsens than improves the remaining cases. CS produces broader but heterogeneous effects, with more favorable outcomes on datasets containing categorical features.  Hence we say that is a mistake to assume  that additional analytical complexity yields more dependable recommendations. 
For example, as shown here, causality is not always the solution to the problems of analytics.
Causal-inspired components should be assessed   before adoption. For software evolution and maintenance, the results emphasize assessing recommendation quality, stability, applicability, and computational cost.

All code and the replication package are publicly available at \url{https://tinyurl.com/causal-workflow}.
\end{abstract}


\section{Introduction}
\label{sec:introduction}

Optimization plays an important role in software maintenance and evolution. Developers use it to tune system configurations, select tests, plan projects, and balance software quality against cost and effort~\cite{sarro2023sbse,li2020evaluate,canfora2015defect}. These decisions may need to be revisited as systems evolve. Configuration-dependent performance can change across releases, affecting which settings remain effective~\cite{kaltenecker2023performance}. As software systems grow, their configurations also become harder to manage~\cite{xu2015hey}, while limited resources make it necessary to prioritize testing and defect prevention~\cite{kamei2012large,abdellatif2015software}. Maintainers therefore need not only good solutions, but also understandable guidance for making and revisiting decisions. Engineers need to understand why a solution was recommended~\cite{chen2018applications}, yet evaluating candidate solutions can require costly building, running, or deployment activities~\cite{8469102,DBLP:conf/wosp/ValovPGFC17}. Consequently, optimization methods must often provide useful recommendations from only a small number of evaluated examples.

\begin{figure*}[!b]
\centering
\begin{minipage}[t]{0.49\textwidth}
\vspace{0pt}
\centering
\textbf{(a) Sample decision tree}

\medskip
{\footnotesize
\begin{framed}
\begin{lstlisting}[basicstyle=\ttfamily\scriptsize]
n:33 win:12    if SharedBuffers > 64
n:10 win: 5    |  if TempBuffers <= 2
n: 5 win: 2    |  |  if SharedBuffers > 128;
n: 5 win: 7    |  |  if SharedBuffers <= 128;
n:23 win:15    |  if TempBuffers > 2
n:16 win: 8    |  |  if WorkMem > 256
n: 6 win: 0    |  |  |  if SharedBuffers <= 128
n: 3 win: 0    |  |  |  |  if trackActivities == 0;
n: 3 win: 1    |  |  |  |  if trackActivities != 0;
n:10 win:13    |  |  |  if SharedBuffers > 128
n: 3 win: 6    |  |  |  |  if TempBuffers > 8;
n: 7 win:16    |  |  |  |  if TempBuffers <= 8
n: 4 win: 2    |  |  |  |  |  if fsync == 0;
n: 3 win:34    |  |  |  |  |  if fsync != 0;
n: 7 win:30    |  |  if WorkMem <= 256
n: 4 win: 2    |  |  |  if fsync == 0;
n: 3 win:66    |  |  |  if fsync != 0;
n:17 win:36    if SharedBuffers <= 64
n: 9 win:25    |  if TempBuffers > 8
n: 5 win:23    |  |  if WorkMem > 1024;
n: 4 win:29    |  |  if WorkMem <= 1024;
n: 8 win:47    |  if TempBuffers <= 8
n: 4 win:42    |  |  if WorkMem > 1024;
n: 4 win:52    |  |  if WorkMem <= 1024;    \end{lstlisting}
\end{framed}
}
\end{minipage}
\hfill
\begin{minipage}[t]{0.49\textwidth}
\vspace{0pt}
\centering
\textbf{(b) Suggested configurations across 20 runs}

\medskip
\footnotesize
\begin{tabular}{@{}cc@{}}
Suggested setting & Score \\
\hline
\texttt{[1, 0, 1, 1, 0, 1, 256, 2 , 4096]}   & 99 \\
\texttt{[1, 0, 1, 1, 0, 0 , 64, 32 ,  256]}    & 98 \\
\texttt{[1, 0, 1, 1, 0, 1, 256, 32 , 256]}   & 98 \\
\texttt{[1, 0, 0, 1, 0, 0, 128, 2 , 4096]}   & 97 \\
\texttt{[1, 0, 0, 0, 0, 1, 256, 32, 4096]}  & 97 \\
\texttt{[1, 0, 1, 1, 1, 0, 128, 32, 4096]}  & 95 \\
\texttt{[1, 0, 1, 0, 0, 1 , 64, 8 , 4096]}    & 94 \\
\texttt{[1, 0, 1, 0, 1, 1 , 64 , 2 , 256]}     & 94 \\
\texttt{[1, 0, 1, 1, 0, 0, 128, 32, 1024]}  & 94 \\
\texttt{[1, 0, 1, 0, 1, 0, 128, 32 , 256]}   & 92 \\
\texttt{[1, 0, 1, 1, 0, 0, 256, 32 , 256]}   & 91 \\
\texttt{[1, 0, 0, 0, 0, 1 , 64, 8 , 4096]}    & 91 \\
\texttt{[1, 0, 1, 0, 1, 0 , 64, 2 , 4096]}    & 91 \\
\texttt{[1, 0, 1, 1, 1, 1, 256, 32, 4096]}  & 91 \\
\texttt{[1, 0, 1, 0, 1, 0, 128, 32, 1024]}  & 90 \\
\texttt{[1, 0, 1, 1, 1, 0, 256, 32 , 256]}   & 89 \\
\texttt{[1, 0, 0, 1, 1, 1, 256, 2 , 4096]}   & 89 \\
\texttt{[1, 0, 1, 1, 0, 0, 256, 32 , 256]}   & 68 \\
\texttt{[1, 0, 0, 1, 1, 0 , 64, 8 , 1024]}    & 62 \\
\texttt{[1, 1, 0, 0, 0, 0, 128, 32, 1024]}  & 61 \\\hline
\end{tabular}
\end{minipage}

\caption{
PostgreSQL optimization example.
(a) A sample decision tree showing branch conditions, node
counts (\texttt{n}), and values labeled \texttt{win()}.
(b) Suggested configurations and their scores across
20 runs; values follow the column order in
Table~\ref{tab:postgres-columns}.}
\label{fig:postgres}
\end{figure*}

One recent approach to this problem is
EZR~\cite{menzies2025case,RAYEGAN2026112897,ganguly2026low},
a state-of-the-art method for software optimization with limited labeled
data. Despite these advantages, EZR faces \emph{model instability}, a problem common to many learning methods.
Running EZR on the same dataset with different random seeds
can produce decision trees with different features, rules,
and structures~\cite{rayegan2026can}.
Such changes raise concerns about the reliability of the
resulting explanations and recommendations.
For practitioners, a model is less useful if its conclusions
depend heavily on nondeterministic choices made during training.
This problem is not limited to EZR.
Similar forms of instability have been reported in effort
estimation~\cite{menzies2012local}, topic
modeling~\cite{agrawal2018wrong}, and defect
prediction~\cite{bangash2020time}.
Decision trees are also known to be sensitive to small changes
in their training data~\cite{breiman1996heuristics,bertsimas2023improving,lee2024assessing}.

One possible response to this instability is to screen potentially misleading associations before constructing the decision tree. Causal reasoning motivates this approach. An association between variables $X$ and $Y$ may arise from direct causation ($X\rightarrow Y$), reverse causation ($Y\rightarrow X$), or confounding ($X\leftarrow Z\rightarrow Y$), where a third variable $Z$ influences both~\cite{pearl2009causality,pearl2018book}. Thus, an association between a configuration option and performance does not, by itself, establish that changing the option will affect performance. A learner that relies on such associations may produce different rules when the sampled data changes. Screening potentially misleading associations could therefore help improve model stability, although conditional-dependence screening alone does not establish causal direction. This possibility motivates our empirical evaluation. However, causal methods are not inherently stable. Hulse et al.~\cite{hulse2025shaky} found that learned causal graphs can change substantially under small data perturbations, reinforcing the need to test whether causal-inspired techniques improve consistency.

This leads to the central questions of this paper:
\begin{quote}
{\bf Do causal-inspired inference improve recommendation quality and stability?}
\end{quote}

To say the least, causal reasoning is attracting growing attention in software
engineering (see Section~\ref{sec:causality}). Rayegan and Menzies~\cite{rayegan2026can} presented a registered report proposing causal-inspired splitting and confounder filtering to investigate whether these techniques could improve model stability without sacrificing optimization quality. That report outlined a planned study and contained no empirical results. Building on its proposal, we develop an improved causal-inspired workflow and provide the first empirical evaluation of this revised approach. Through component ablations, we examine its effects on optimization quality, consistency across repeated runs, and computational cost. Our study follows the report’s central motivation while introducing methodological improvements and focusing on quantitative optimization outcomes. We refer to our approach as \emph{causal-inspired} because it uses statistical tests motivated by causal reasoning, rather than learning a causal graph or relying on do-calculus. Although our experiments focus on EZR, the results may also offer useful lessons for other decision-tree-based optimization methods.

We investigate three research questions:

\begin{enumerate}
\item \textbf{RQ1 -- Overall Effectiveness:}
How does the full causal-inspired workflow compare with EZR
in optimization quality and stability across repeated runs,
and what tradeoffs arise between these outcomes?

\item \textbf{RQ2 -- Component Contributions and Budget Sensitivity:}
How do confounder filtering and causal-inspired splitting, individually and in combination, affect optimization quality and stability, and how do these effects vary across labeling budgets?

\item \textbf{RQ3 -- Computational Cost and Dataset Characteristics:}
What computational overhead do the causal-inspired workflow and its components introduce relative to EZR, and which dataset characteristics are associated with improvements in optimization quality and stability?

\end{enumerate}

To answer these questions, we conduct paired experiments on optimization tasks from the MOOT repository. Doing an ablation study on the components of our causal-inspired workflow, we compare multiple treatments with the original EZR. We evaluate each treatment in terms of optimization quality, prediction stability, and runtime. We also examine whether the observed differences are large enough to matter in practice. To support reproducibility, we publicly release the implementation, experimental results, and replication package at \url{https://tinyurl.com/causal-workflow}.


\subsection{Motivating Example}
\label{sec:motivating}

Consider a maintainer tuning PostgreSQL under a limited measurement budget. An optimizer such as EZR uses a small set of evaluated configurations to recommend promising settings and summarize them through decision-tree rules. Figure~\ref{fig:postgres}(a) shows one such tree, illustrating how configuration options form rules that guide recommendations. Repeating the optimization with different sampled configurations or seeds can produce different recommendations, as illustrated by the 20 runs in Figure~\ref{fig:postgres}(b). The reported scores range from 61 to 99, showing that variation extends beyond the selected settings to their assessed quality. This raises a practical question for maintainers: can causal-inspired workflow (Section~\ref{sec:Causal}) make recommendation quality more consistent without sacrificing performance? We investigate this question using datasets from MOOT, with PostgreSQL as a running example\footnote{Full dataset available at \url{https://github.com/timm/moot/blob/master/optimize/systems/PostgreSQL.csv}}. Table~\ref{tab:postgres-columns} summarizes its configuration inputs and performance objective.

\begin{table}[t]
\centering
\vspace{-10pt}
\footnotesize
\begin{tabular}{@{}ll@{}}
Column & Description \\
\hline
\texttt{root} & Constant input (always 1) \\
\texttt{fsync} & Synchronize updates to disk \\
\texttt{synchronousCommit} & Commit synchronization mode \\
\texttt{fullPageWrites} & Full-page logging for recovery \\
\texttt{trackActivities} & Track current query activity \\
\texttt{trackCounts} & Collect database activity statistics \\
\texttt{SharedBuffers} & Shared database buffer memory \\
\texttt{TempBuffers} & Temporary-table buffer memory \\
\texttt{WorkMem} & Memory for sorting and hashing \\
\texttt{Performance-} & Performance objective (minimize) \\
\hline
\end{tabular}
\caption{Features of the PostgreSQL dataset.}
\label{tab:postgres-columns}
\end{table}

\section{Causality in Software Engineering}
\label{sec:causality}

Causal reasoning distinguishes between \emph{seeing} and
\emph{doing}: an association tells us that two variables move together,
while a causal relationship tells us what happens when one of them is
changed~\cite{pearl2009causality,pearl2018book}.
Pearl argues that this distinction is a fundamental limitation of
purely associational machine learning, and that a ``causal
revolution'' is needed to move past it~\cite{pearl2018seven}.
Causal relationships also carry a promise of stability.
Peters et al.\ show that, unlike spurious associations, the relationship
between a target and its direct causes stays the same across
environments~\cite{peters2016causal}.
If a learner relied only on causal relationships, its conclusions
should therefore change less when its training data changes.

These ideas have attracted considerable interest in software
engineering, enough to support several recent literature
reviews~\cite{siebert2023applications,chadbourne2023applications,giamattei2025review}.
Table~\ref{tab:causal-survey} summarizes one such review,
which found causal methods applied across the software life cycle,
most often in testing and most often in the form of causal graphs.
Giamattei et al.\ report applications to fault localization,
testing and analysis, KPI prediction, defect prediction, anomaly
detection, and threat modeling~\cite{giamattei2025review}.
They also found that Granger causality~\cite{granger1969investigating}
is the most frequently used causal discovery method, followed by custom
algorithms and the PC algorithm~\cite{spirtes2000causation}.

Specific applications include
root-cause analysis of defects~\cite{johnson2020causal},
testing of autonomous driving systems~\cite{giamattei2024causal},
generation of metamorphic test cases from causal
graphs~\cite{clark2023metamorphic},
project risk analysis~\cite{hu2013risk},
and traceability in software maintenance~\cite{jaber2013traceability}.
Closer to this paper,
Unicorn uses causal models to explain and optimize the performance of
configurable systems~\cite{iqbal2022unicorn},
and PromiseTune uses causal inference to find promising
configurations, outperforming several existing tuners~\cite{Chen2026PromiseTune}.
Causal methods are also being used to interpret neural models of
code~\cite{palacio2024theory,rodriguez2023benchmarking}, and
general-purpose libraries such as DoWhy make causal effect estimation
readily available to SE researchers~\cite{sharma2020dowhy}.
Most recently, Velasco et al.\ proposed placing causal inference at the
center of AI-assisted empirical SE research, arguing that most
empirical SE studies report statistical associations rather than
causal relationships~\cite{velasco2026eclair}.

\begin{table}[t]
\centering
\footnotesize
\begin{tabular}{@{}lr@{\hspace{1.5em}}lr@{}}
\textbf{SE field} & \textbf{N} & \textbf{Causal technique} & \textbf{N} \\
\hline
Testing      & 17 & Causal graph                & 17 \\
Deployment   &  9 & Groundwork for causality    & 12 \\
Design       &  7 & Bayesian model              &  5 \\
Development  &  5 & Granger causality test      &  3 \\
Maintenance  &  5 & Difference-in-differences   &  2 \\
Collaboration&  1 & Counterfactual prediction   &  2 \\
             &    & Other                       &  3 \\
\hline
\end{tabular}
\caption{Applications of causality in SE, by number of papers
(from the survey of Chadbourne and Eisty~\cite{chadbourne2023applications}).}
\label{tab:causal-survey}
\end{table}

But tools can be widely used and still be misleading.
Hulse et al.\ found that causal graphs learned from SE data can change
substantially after small changes to that
data~\cite{hulse2025shaky}.
Even so, given this level of interest in causality, a natural
inference is that the unstable structures learned by symbolic models,
such as the varying trees and recommendations of
Figure~\ref{fig:postgres}, might be due to poor use of causal
inference.
In this view, a learner that splits on whatever association looks best
in its current sample will pick up confounded associations that come
and go from one sample to the next.
Screening out such associations before learning should then yield
models that are more stable and no less effective.

\section{Method}
\subsection{EZR: Baseline Optimization Workflow}
\label{sec:ezr}

EZR combines budgeted sampling with a lightweight decision tree
to identify promising configurations~\cite{menzies2026aieasylessonslearned}.
It begins by labeling a small random sample, ranking these
configurations by their distance to the ideal objective values
($d2h$), and dividing them into \textit{best} and \textit{rest}. Distance-to-heaven ($d2h$) is a measure to evaluate configuration quality, which combines the normalized objectives into a single score:
\begin{equation}
 d2h(x)=\sqrt{\frac{1}{m}\sum_{i=1}^{m}
                  \bigl(o_i(x)-h_i\bigr)^2},
\end{equation}
where $m$ is the number of objectives and $o_i(x)=(y_i(x)-l_i)/(u_i-l_i)$ is the min--max normalized value of objective $i$. The ideal value $h_i$ is $1$ for objectives to maximize and $0$ for objectives to minimize. Smaller $d2h$ values indicate better configurations. For reporting, EZR converts this distance into a
\emph{win} score:
\begin{equation}
 \operatorname{win}(x)=100\left(
 1-\frac{d2h(x)-d_{\min}}
          {\overline{d}-d_{\min}}\right),
 \label{eq:ezr-win}
\end{equation}
where $d_{\min}$ and $\overline{d}$ are the minimum and mean $d2h$ values in the full dataset. Lower $d2h$ values (or higher $win()$) indicate better configurations.

Next, an acquisition function selects additional configurations for labeling, updating these groups as new labels become available, until the labeling budget $n_1$ is reached. 

Once the labeling budget is exhausted, inspired by the Tree of Parzen Estimators (TPE) framework~\cite{watanabe2023tree}, EZR begins building the decision tree. Starting from all labeled rows $R$, the tree greedily picks the feature $j$ and cut $c$ (a threshold $x_j\le c$ for numeric features, an equality test for categorical ones) that minimize the size-weighted spread of $y$ in the two children $R_L$ and $R_R$:
\begin{equation}
  S(j,c)=\frac{|R_L|\,\sigma(R_L)+|R_R|\,\sigma(R_R)}{|R|},
  \label{eq:spread}
\end{equation}
where $\sigma$ is the sample standard deviation. Minimizing $S$ is the same as maximizing the standard-deviation reduction $\sigma(R)-S(j,c)$ used by M5~\cite{quinlan1992learning}, a close relative of the variance reduction of CART~\cite{breiman1984classification}. A cut is admissible only if it leaves at least $\ell$ rows on each side, where $\ell$ is the minimum leaf size.

The procedure recurses on each child and stops when a node has fewer than $\ell$ rows or no admissible cut remains. There is no pruning, so $\ell$ alone limits depth and complexity. Each node stores the mean target of its rows, and a leaf's value is its prediction. The tree is thus a short set of human-readable if--then rules over features and thresholds that expose which settings drive near-optimal configurations. Because every split is a greedy minimum over all features and cuts, a different labeled sample can flip a near-tie between candidates. That is one route by which small perturbations of the labels change the tree.

To find the optimal configuration from the unlabeled pool, EZR then ranks the hold-out configurations by these predictions, labels the top $n_2$ candidates, and returns the best among them according to their observed objective scores. This checking step accounts for uncertainty in a tree built using a few labels. Evaluating a small set of promising candidates reduces reliance on a single prediction. The checking budget $n_2$ is small, typically five configurations. The complete workflow therefore requires $n_1+n_2$ labels when both budgets can be completed.


\subsection{Causal-Inspired workflow}
\label{sec:Causal}
Our causal-inspired workflow modifies EZR's tree construction through two components. First, a confounder-filtering step screens features whose association with optimization quality may be explained by other features. Second, an alternative split criterion replaces EZR's original split scoring when constructing the decision tree. Together, these components aim to reduce reliance on potentially misleading associations while retaining features useful for optimization. The following subsections describe each component in turn.

\subsubsection{Confounder Filtering}
\label{sec:Confounder}
The confounder filter examines whether a feature's association with optimization quality persists after conditioning on another feature. The target $Y$ is obtained by discretizing the $d2h$ scores of the labeled configurations. Numeric features and the target are mapped into ten bins using a logistic approximation to the normal cumulative distribution. Symbolic features and binary numeric features retain their categories. These bins approximate equal-probability intervals under the assumed distribution, rather than empirical quantiles.

For discrete variables, dependence is measured by the reduction in target impurity:
\begin{equation}
 D(X,Y)=I(Y)-\sum_x p(x)I(Y\mid X=x),
\end{equation}
where $I$ is Gini impurity in our configuration. A permutation test identifies features whose observed dependence exceeds that expected after shuffling $Y$, using a nominal significance threshold of $\alpha=0.1$. These features enter pairwise screening. For each pair $(X,Z)$, conditional dependence is
\begin{equation}
\begin{aligned}
 D(X,Y\mid Z)
 &= \sum_z p(z)\Bigl[I(Y\mid Z=z) \\
 &\qquad - \sum_x p(x\mid z)
 I(Y\mid X=x,Z=z)\Bigr].
\end{aligned}
\end{equation}
The association is considered screened by $Z$ when
\begin{equation}
 \frac{D(X,Y\mid Z)}{D(X,Y)}\leq 0.1,
\end{equation}
provided $D(X,Y)$ is non-negligible.

In the supplied implementation, a one-way screening relationship retains $X$ and removes $Z$. When screening holds in both directions, the feature with the smaller ratio $I(X\mid Y)/I(Y)$ is retained. Pairs are processed sequentially, excluding features already marked for removal. Features that fail the relevance test are not removed by that test alone. These pairwise checks provide a lightweight alternative to learning a complete causal structure, which can be computationally expensive and sensitive to sampling noise when few labels are available.

\subsubsection{Causal Splits}
\label{sec:Splits}
After filtering, the tree is constructed using the discretized features and target defined above. At each node, a candidate split separates one feature value from all remaining values:
\begin{equation}
 S_L=\{r\in S:X_j(r)=v\},
 \qquad
 S_R=\{r\in S:X_j(r)\neq v\}.
\end{equation}
For numeric features, $v$ denotes a discretized bin, and for symbolic features, it denotes a category. The residual target impurity after splitting is
\begin{equation}
 I_{\mathrm{split}}(j,v)=
 \frac{|S_L|}{|S|}I(Y\mid S_L)
 +\frac{|S_R|}{|S|}I(Y\mid S_R),
\end{equation}
where $Y$ is the discretized $d2h$ target and $I$ is Gini impurity in our configuration. Each candidate is scored by its normalized impurity reduction:
\begin{equation}
 R(j,v)=1-
 \frac{I_{\mathrm{split}}(j,v)}{I(Y\mid S)}.
 \label{eq:causal-split}
\end{equation}
This score measures the fraction of the node's target impurity removed by the split. Unlike the original EZR tree, the same criterion is applied to both numeric and symbolic features.

The tree greedily selects the feature and value with the largest $R(j,v)$, requiring both branches to satisfy the minimum leaf size. A split is accepted only when $R(j,v)>0.02$. Recursion stops when the target impurity is negligible or no admissible split exceeds this threshold. Although split selection uses discretized targets, each terminal node predicts the mean of the original continuous $d2h$ values. The resulting tree is then used for candidate ranking and checking as described for EZR.

\section{Experimental Design}
\subsection{Datasets}
\label{sec:exp-datasets}
We evaluate our methods on the 127 optimization datasets categorized in Table~\ref{tab:moot_datasets}, from the MOOT repository~\cite{menzies2026mootrepositorymultiobjectiveoptimization}. MOOT brings together tasks from software engineering, systems research, and related application domains, with varying numbers of features, objectives, and candidate configurations. Its software engineering tasks include software configuration, performance tuning, software product lines, project health, and process modeling. These tasks provide a relevant setting for studying whether causal-inspired filtering improves optimization quality and stability under limited labeling budgets.

We also use the PostgreSQL configuration dataset as a running example to illustrate sampling, feature filtering, tree construction, and recommendation. It contains nine configuration features and one performance objective. The complete evaluation uses all 127 datasets, including both single-objective and multi-objective tasks.

\begin{table}[t]
\centering
\scriptsize
\setlength{\tabcolsep}{3pt}
\renewcommand{\arraystretch}{1.1}
\begin{tabularx}{\columnwidth}{@{}Xrrrr@{}}
\hline
\textbf{Dataset Category} &
\textbf{Datasets} &
\textbf{Features} &
\textbf{Objectives} &
\textbf{Rows} \\
\hline
Software configurations
& 25 & 3--88 & 2--3 & 197--86,059 \\

PromiseTune configurations
& 12 & 9--35 & 1 & 864--166,975 \\

Cloud
& 11 & 3--39 & 1 & 192--4,654 \\

Software project health
& 35 & 5 & 2--3 & 10,001 \\

Scrum
& 3 & 124 & 3 & 1,001--100,001 \\

Feature models
& 8 & 128--1,044 & 3 & 10,001 \\

Software process models
& 10 & 9--27 & 3--5 & 93--20,001 \\

Software testing
& 2 & 9 & 1 & 5,161 \\
\hline
Miscellaneous
& 3 & 5--38 & 2--5 & 205--1,600 \\

Behavioral
& 4 & 26--55 & 1--3 & 82--17,738 \\

Financial
& 4 & 19--77 & 2--5 & 1,460--20,000 \\

Human health
& 3 & 20--64 & 1--3 & 2,938--25,000 \\

Sales
& 5 & 14--31 & 1--8 & 247--2,206 \\

Reinforcement learning
& 2 & 9--11 & 3--4 & 224--318 \\
\hline
\textbf{Total}
& \textbf{127} & & & \\
\hline
\end{tabularx}
\caption{Overview of the 127 MOOT datasets introduced by~\cite{menzies2026mootrepositorymultiobjectiveoptimization}. For each category, we report the number of datasets and the ranges of feature counts, objective counts, and dataset sizes. \protect\footnotemark}
\label{tab:moot_datasets}
\end{table}

\footnotetext{Detailed dataset descriptions are available at \url{http://tiny.cc/moot}.}

\subsection{Experimental Setup}
\label{sec:exp-setup}
We compare four treatments to assess the individual and combined effects of confounder filtering and causal-inspired splits:
\begin{itemize}
    \item \textbf{EZR}: the original baseline.
    \item \textbf{EZR - CF}: confounder filtering followed by EZR's original tree construction.
    \item \textbf{CS}: causal-inspired tree construction without confounder filtering.
    \item \textbf{CS - CF}: confounder filtering followed by causal-inspired tree construction.
\end{itemize}
Within each repetition, all treatments share the same training--holdout partition, labeled configurations, labeling budget $n_1$, and checking budget $n_2$. EZR - CF retains the original feature representation for tree construction, while CS and CS - CF share the same discretization and alternative tree-building rules.

We evaluate optimization quality and its consistency across repeated runs. The corresponding measures are defined in a later subsection. Comparing CS - CF with EZR addresses RQ1, while comparisons across the four treatments isolate the component contributions for RQ2. For RQ3, we examine how these effects vary with dataset characteristics and report runtime costs, to identify when the additional computation yields useful benefits. It is worth mentioning that throughout this paper, “\textit{stability}” and “\textit{consistency}” refer exclusively to variation in achieved optimization quality (measured by the win-score gap across repeated runs). We do not assess whether runs produce the same recommended configurations, selected features, decision rules, or tree structures.

\subsection{Metrics and Statistical Analysis}
\subsubsection{Optimization quality}
\label{sec:quality}
We repeat each treatment 20 times using different random seeds. In repetition $i$, let $\hat{x}_i$ be the configuration recommended by the treatment and let $x_i^*$ be the best available configuration in that repetition's hold-out pool:
\begin{equation}
 x_i^*=\operatorname*{arg\,min}_{x\in H_i}d2h(x),
\end{equation}
where $H_i$ denotes the hold-out pool. We measure the recommendation's shortfall from this reference using the win-score gap:
\begin{equation}
 g_i=\operatorname{win}(x_i^*)
     -\operatorname{win}(\hat{x}_i).
\label{eq:error}
\end{equation}
A gap of zero indicates that the treatment recommends a configuration with the best available objective score. Larger gaps indicate poorer recommendations. For each dataset and treatment, we summarize these gaps using root mean squared error:
\begin{equation}
 \operatorname{RMSE}=
 \sqrt{\frac{1}{20}\sum_{i=1}^{20}g_i^2}.
\end{equation}
Lower RMSE is better, with larger shortfalls receiving greater weight. The hold-out optimum is used only for retrospective evaluation and is not available to the learner. All treatments use the same hold-out pool and win-score normalization within each repetition.

\subsubsection{Optimization Consistency.}
\label{sec:stability}
We measure stability by the variation in a treatment's win-score gaps across the 20 repetitions. Using the same gaps $g_i$ defined above, we calculate their sample standard deviation:
\begin{equation}
 \operatorname{Stability}=
 \sqrt{\frac{1}{20}\sum_{i=1}^{20}
                    (g_i-\bar{g})^2},
 \qquad
 \bar{g}=\frac{1}{20}\sum_{i=1}^{20}g_i.
\end{equation}
Lower values indicate more consistent optimization quality relative to the best configuration available in each repetition's hold-out pool. This measure captures consistency in recommendation quality, rather than whether the same configuration is selected across runs. We interpret it alongside RMSE, since consistently poor recommendations can also have low variability.

\begin{figure*}[t]
    \centering
    \includegraphics[width=\textwidth]
        {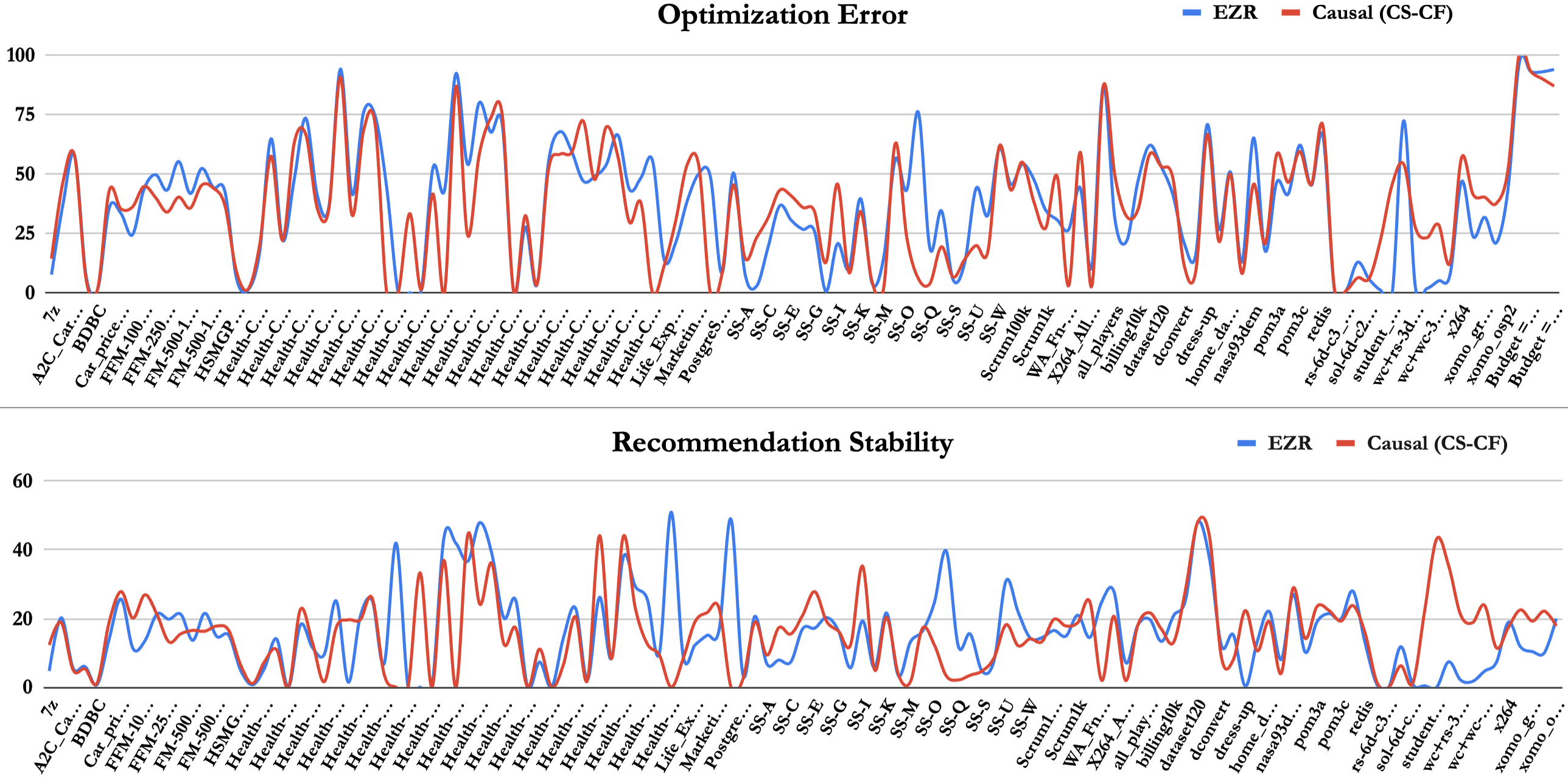}
    \caption{EZR (Blue) and the full causal-inspired workflow (CS-CF in Red) across 127 datasets at a labeling budget of 50. The upper panel shows RMSE computed across 20 repeated runs and the lower panel shows the standard deviation across repeats. Lower values indicate better accuracy and consistency, respectively. Dataset order is identical in both panels.}
    \label{fig:rq1-results}
\end{figure*}

\subsubsection{Statistical Analysis}
\label{sec:statistics}
We analyze optimization quality and stability separately using the \textit{top-set} procedure. For each metric, treatments are ordered by their mean scores, with lower values preferred. The procedure considers divisions between adjacent treatments and selects the division that maximizes the size-weighted separation of the two group means:
\begin{equation}
 B=
 \frac{n_L(\mu_L-\mu)^2+
       n_R(\mu_R-\mu)^2}{n_L+n_R},
\end{equation}
where $n_L,n_R$ and $\mu_L,\mu_R$ denote the numbers of observations and pooled means in the two groups, and $\mu$ is their combined mean. Candidate divisions must have a mean difference greater than $0.01$.

The selected groups are compared using the two-sample Kolmogorov--Smirnov statistic~\cite{massey1951kolmogorov} and the absolute Cliff's delta~\cite{rosenthal1994parametric, sawilowsky2009new, macbeth2011cliff}:
\begin{align}
 D_{\mathrm{KS}}&=\sup_z|F_L(z)-F_R(z)|,\\
 |\delta|&=
 \frac{\left|\sum_{a\in L}\sum_{b\in R}
 [\mathbf{1}(a>b)-\mathbf{1}(a<b)]\right|}
 {n_Ln_R}.
\end{align}
The groups are treated as indistinguishable only when both
\begin{equation}
 D_{\mathrm{KS}}\leq
 1.36\sqrt{\frac{n_L+n_R}{n_Ln_R}}
 \quad\text{and}\quad
 |\delta|\leq0.195.
\end{equation}
For each dataset and treatment, statistical comparisons use the 20 run-level win-score gaps defined in Equation~\ref{eq:error}. RMSE and standard deviation summarize these gaps descriptively and are not inputs to the tests. The K--S cutoff uses the conventional asymptotic threshold at $\alpha=0.05$. If either the K--S or Cliff’s delta threshold is exceeded, the procedure discards the group with the higher mean gap and repeats within the retained group. Otherwise, it returns the remaining treatments as the top set. A treatment’s top-set membership count is the number of datasets on which it is retained. These comparisons assess differences between gap distributions, rather than specifically testing differences in variability.

\section{Results}
\subsection{RQ1: Overall Effectiveness}
\label{sec:results-rq1}

We compared EZR with the full causal-inspired workflow, CS-CF, using a labeling budget of 50, following the budget recommended in prior work~\cite{ganguly2026low}. Optimization quality was measured by RMSE computed across 20 repeated runs, and stability by the standard deviation across repeats. Lower values indicate better outcomes for both metrics. Figure~\ref{fig:rq1-results} presents the results across 127 datasets. For optimization quality, CS-CF belonged to the retained top set on 101 datasets, compared with 97 for EZR. For recommendation-quality consistency, both treatments belonged to the top set on 118 datasets. Both treatments contribute to these counts when the procedure does not separate them. Thus, CS-CF had a slightly higher top-set membership count for optimization quality and the same count for consistency.  These summaries do not establish overall superiority across datasets.

Direct comparisons of the reported values likewise reveal mixed outcomes. CS-CF reduced RMSE on 62 datasets and increased it on 58, with seven equal results. Stability improved on 60 datasets and worsened on 60, again with seven equal results. Both metrics improved together on 50 datasets and worsened together on 48 and the remaining 22 datasets exhibited an accuracy--stability tradeoff.

Overall, at the recommended labeling budget, the full workflow did not demonstrate a consistent stability improvement over EZR. Its slightly higher top-set membership count for optimization quality was accompanied by mixed numerical outcomes across datasets, motivating the component-level analysis in RQ2.

\begin{figure*}[t]
    \centering
    \includegraphics[width=\textwidth]
        {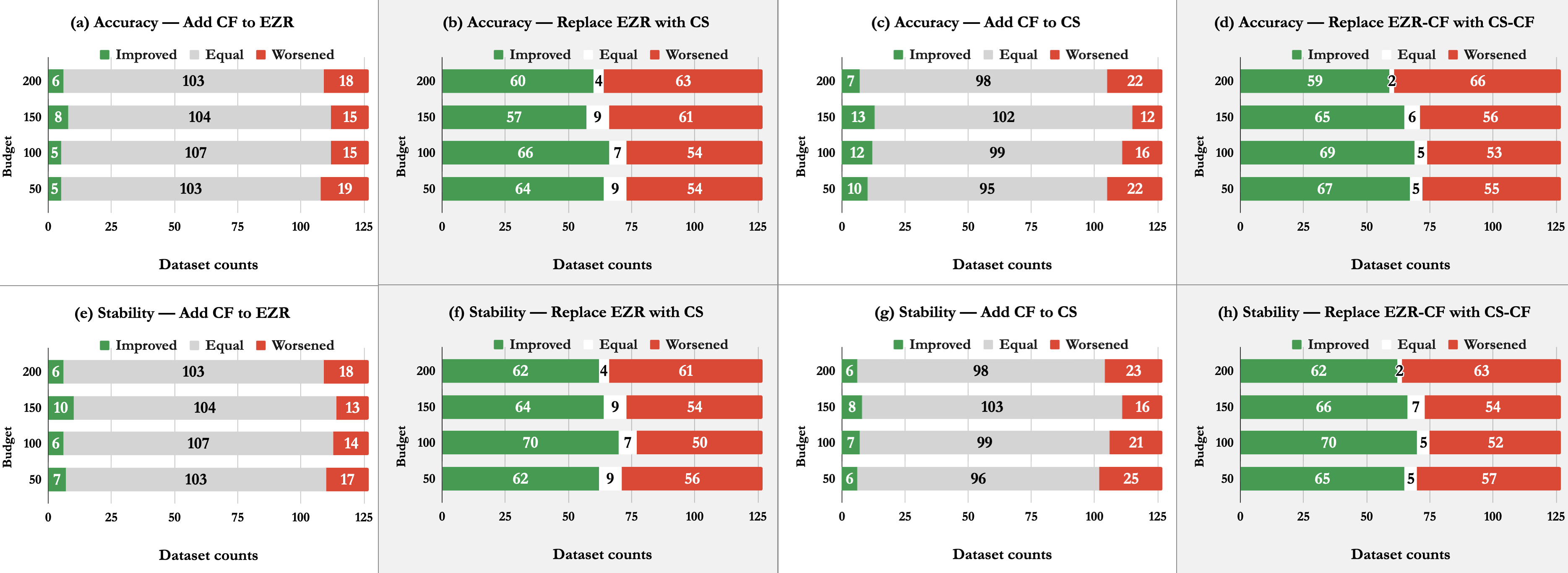}
    \caption{Effects of confounder filtering (CF) and causal-inspired splitting (CS) across 127 datasets and four labeling budgets. Panels (a, e) compare EZR with EZR-CF; (b, f) compare EZR with CS; (c, g) compare CS with CS-CF; and (d, h) compare EZR-CF with CS-CF. The top row reports accuracy, measured by RMSE computed across 20 repeated runs, and the bottom row reports stability, measured by standard deviation across repeats. Green, gray/white, and red segments indicate dataset counts with improved, equal, and worsened outcomes, respectively; lower values are better for both metrics. Equality denotes identical reported values, and the categories represent numerical comparisons rather than statistical significance.}
    \label{fig:rq2-results}
\end{figure*}

\subsection{RQ2 -- Component Contributions and Budget Sensitivity}
\label{sec:results-rq2}

We examined the contributions of confounder filtering (CF) and causal-inspired splitting (CS) through four comparisons at labeling budgets of 50, 100, 150, and 200. Figure~\ref{fig:rq2-results} reports the numbers of datasets on which each modification improved, preserved, or worsened accuracy and stability. Accuracy is measured by RMSE computed across 20 repeated runs, and stability by the standard deviation across repeats. Lower values are better for both. Equal outcomes indicate identical reported values, rather than statistical equivalence.

\textit{Confounder filtering generally preserved the reported outcomes.}
When added to EZR, CF left accuracy and stability unchanged on 103--107 of the 127 datasets at each budget (Figures~\ref{fig:rq2-results}a and~\ref{fig:rq2-results}e). Among the remaining datasets, deterioration was consistently more frequent than improvement. At budget 50, for example, accuracy improved on five datasets and worsened on 19, while stability improved on seven and worsened on 17. This pattern persisted across the larger budgets.

Adding CF to CS produced similar results (Figures~\ref{fig:rq2-results}c and~\ref{fig:rq2-results}g). Depending on the budget, accuracy remained unchanged on 95--102 datasets and stability on 96--103. Accuracy deteriorations exceeded improvements at budgets 50, 100, and 200. Budget 150 was the only exception, with 13 improvements and 12 deteriorations. Stability deteriorations exceeded improvements at every budget. Thus, increasing the labeling budget did not reveal a consistent benefit from CF.

\textit{Causal-inspired splitting produced broader but mixed effects.}
Without CF, replacing EZR with CS changed both metrics on 118--123 datasets at each budget (Figures~\ref{fig:rq2-results}b and~\ref{fig:rq2-results}f). At the recommended budget of 50, accuracy improved on 64 datasets and worsened on 54, while stability improved on 62 and worsened on 56. The largest improvement--deterioration margins occurred at budget 100 with 66 versus 54 for accuracy and 70 versus 50 for stability. At budget 200, however, accuracy deteriorations slightly exceeded improvements (63 versus 60), and stability outcomes were nearly balanced (62 improvements versus 61 deteriorations).

With CF enabled, replacing EZR-CF with CS-CF showed a similar pattern (Figures~\ref{fig:rq2-results}d and~\ref{fig:rq2-results}h). Accuracy improvements exceeded deteriorations at budgets 50, 100, and 150, but this relationship reversed at budget 200, with 59 improvements and 66 deteriorations. Stability improvements also exceeded deteriorations at the first three budgets, whereas the counts were nearly equal at budget 200 (62 versus 63).

Overall, CS affected substantially more datasets than CF and showed modest descriptive advantages at some budgets, particularly 100. These advantages were not consistent across all budgets or datasets. CF usually preserved the reported outcomes and, when outcomes differed, more often worsened than improved them. The budget-specific patterns are descriptive and do not by themselves establish a statistically significant dependence on labeling budget.

\subsection{RQ3: Cost and Applicability}
\label{sec:results-rq3}

\begin{table}[t]
\centering
\small
\setlength{\tabcolsep}{0pt}
\begin{tabular}{@{}c@{\hspace{9pt}}c@{\hspace{10pt}}c@{\hspace{10pt}}c@{\hspace{10pt}}c@{}}
Budget & EZR & EZR-CF & CS & CS-CF \\
\hline
50  & 98  & 1,011 ($10.32\times$) & 251 ($2.56\times$) & 1,165 ($11.89\times$) \\
100 & 201 & 1,690 ($8.41\times$)  & 422 ($2.10\times$) & 1,921 ($9.56\times$) \\
150 & 316 & 2,374 ($7.51\times$)  & 541 ($1.71\times$) & 2,607 ($8.25\times$) \\
200 & 438 & 3,013 ($6.88\times$)  & 653 ($1.49\times$) & 3,239 ($7.39\times$) \\
\hline
\end{tabular}
\caption{Total runtime in seconds across 127 datasets.
Parentheses give runtime relative to EZR at the same budget.}
\label{tab:runtime}
\end{table}

\textit{Computational cost.}
Table~\ref{tab:runtime} summarizes total runtime across the benchmark suite. CF introduced substantially more overhead than CS: EZR-CF required 6.88--10.32$\times$ the runtime of EZR, compared with 1.49--2.56$\times$ for CS. The full workflow required 7.39--11.89$\times$ the baseline runtime. Absolute runtime increased with labeling budget for every treatment, while relative overhead decreased.

\textit{Applicability.}
We examined component outcomes at the recommended labeling budget of 50, grouping datasets by their numeric and categorical feature composition. CS improved accuracy on 16 of 19 entirely categorical datasets (84.2\%) and 42 of 70 mixed datasets (60.0\%), compared with only six of 38 entirely numeric datasets (15.8\%). Stability showed a similar pattern, improving on 73.7\%, 52.9\%, and 28.9\% of these groups, respectively.

Adding CF to CS left most reported outcomes unchanged in every group. Among mixed datasets, CF worsened accuracy on 17 datasets while improving it on seven, and worsened stability on 19 while improving it on four. Neither the entirely numeric nor entirely categorical group showed consistent improvements across both metrics.

These descriptive results suggest that CS is more promising for \textbf{datasets containing categorical features} than for entirely numeric datasets in this benchmark suite. CF offered no similarly clear applicability advantage. Feature composition should therefore be viewed as an observed association rather than a validated rule for selecting a method.

\section{Discussions and Future Work}
\subsection{Implications for Evolution and Maintenance}

\paragraph{Additional complexity should earn its place.}
Maintainers may need to revisit optimization decisions as configurations, workloads, and software versions change. In this setting, an additional analytical step is useful only if its benefits justify the effort required to execute, understand, and maintain it. Our evaluation provides no consistent evidence that the full causal-inspired workflow improves recommendation quality and stability over EZR. The component analysis further shows that filtering usually preserves the reported outcomes while introducing substantial computational overhead. These findings support retaining EZR as a practical starting point and evaluating additional components against it before adoption.

This recommendation concerns the evaluated implementation and benchmark suite. The experiments assess variation across repeated runs, rather than behavior across successive software releases. They therefore do not establish whether either workflow produces recommendations that remain effective as a system evolves.

\paragraph{Consistency and quality must be evaluated together.}
A stable optimizer is not necessarily a useful optimizer: consistently poor recommendations can have low variability. Conversely, improved optimization quality may come with greater variation across runs. For maintenance decisions, both outcomes matter because engineers need recommendations that are effective and sufficiently dependable to act upon. Evaluations should therefore report recommendation quality alongside its variation, rather than treating reduced standard deviation as sufficient evidence of improvement.

The distinction between outcome stability and explanation stability is also important. Our measurements concern variation in recommendation quality. They do not establish that a method selects the same configuration, learns the same tree, or produces consistent explanations across runs. Claims about maintainable or trustworthy explanations require direct evaluation of those properties.

\begin{table}[t]
\centering
\footnotesize
\setlength{\tabcolsep}{10pt}
\begin{tabular}{l c c c c}
 & \multicolumn{2}{c}{Accuracy} & \multicolumn{2}{c}{Stability} \\
Composition &  CS & CF & CS & CF \\
\hline
Numeric (38 datasets)    &  15.8\% & 5.3\%  & 28.9\% & 2.6\% \\
Mixed  (70 datasets)     & 60.0\% & 10.0\% & 52.9\% & 5.7\% \\
Categorical (19 datasets) & \textbf{84.2\%} & 5.3\%  & \textbf{73.7\%} & 5.3\% \\
\hline
\end{tabular}
\caption{Percentage of datasets improved at labeling budget 50, grouped by input feature types: Numeric contains only numeric features, Categorical contains only categorical features, and Mixed contains both. Column CS compares EZR with CS; CF compares CS with CS-CF. Accuracy improvement means lower RMSE, and stability improvement means lower standard deviation across repeats. Remaining datasets had equal or worse reported outcomes.}
\label{tab:applicability}
\end{table}

\paragraph{Applicability should guide evaluation, not prescribe deployment.}
The feature-composition results suggest a useful direction for evaluating CS: its outcomes were more favorable on categorical and mixed datasets than on entirely numeric datasets. This makes feature composition a candidate consideration when choosing which alternatives to evaluate for a maintenance task. It does not provide a validated rule for automatically selecting CS.

One possible explanation lies in the representation and tree-building changes introduced by CS. Numeric features are discretized and evaluated through value-versus-rest splits, whereas EZR uses numeric thresholds. Consequently, the observed differences may reflect how these representations fit particular datasets, rather than a benefit from causal reasoning. Dataset domains and other characteristics may also contribute. Further experiments should separate these factors before assigning a mechanism to the observed pattern.

\paragraph{Assess computation within the operational workflow.}
The runtime results distinguish two costs that can otherwise be conflated: the cost of obtaining labels and the computation performed by the optimizer. Holding the labeling budget fixed does not make treatments equally expensive. Filtering increased computation substantially, despite offering no consistent additional benefit in the reported outcomes.

The practical importance of this overhead depends on the deployment setting. Repeated optimization across many projects, configurations, or updates can accumulate computational costs, while expensive system measurements may make optimizer runtime a smaller part of the overall process. Adoption decisions should therefore consider absolute runtime, measurement costs, and observed benefits together. The benchmark timings alone do not determine end-to-end operational cost.

\subsection{Interpretation and Research Implications}

\paragraph{The negative result has a defined scope.}
Our findings concern lightweight conditional-dependence filtering and an alternative tree-building workflow. These techniques do not identify a causal graph or estimate the effects of interventions. Their limited benefits should therefore not be interpreted as evidence against causal reasoning in general. Rather, the evaluation shows that causal motivation alone does not ensure improved optimization outcomes. Our findings do not contradict PromiseTune~\cite{Chen2026PromiseTune}, which uses causal graphs and effect estimates to guide Bayesian optimization. We evaluate different mechanisms within EZR, so the reported benefits need not transfer to our workflow.

\paragraph{Ablations reveal where further investigation is worthwhile.}
Evaluating only the combined workflow would obscure the different behavior of its components. CS changed outcomes broadly, with both improvements and deteriorations, while CF usually left the reported values unchanged. This distinction motivates different follow-up studies. For CS, future work should isolate discretization, split scoring, and stopping rules. For CF, it should record which features are removed and whether those removals affect the resulting tree and recommendations.

Further evaluation should also test structural stability, transfer across software versions or workloads, and whether the observed feature-composition patterns persist on additional datasets. These studies would connect the present benchmark findings more directly to the demands of software evolution and maintenance.

\section{Threats to Validity}

\paragraph{Construct validity.}
Stability measures variation in recommendation quality, not consistency of configurations, tree structures, or explanations.

\paragraph{Internal and conclusion validity.}
Treatments share experimental inputs within each repetition, but 20 repeats may not capture all variability. Budget and feature-group comparisons are descriptive and related datasets may also limit independence.

\paragraph{External validity.}
The 127 benchmark datasets may not represent all maintenance tasks. Fixed-dataset experiments do not establish robustness across software releases or changing workloads. Conclusions apply to the evaluated EZR extensions and settings, rather than causal methods generally.

\section{Conclusion}

We evaluated whether a causal-inspired extension of EZR improves optimization quality and stability under limited labeling budgets. The study compared EZR, confounder filtering (CF), causal-inspired tree construction (CS), and their combination across 127 datasets, four labeling budgets, and 20 repeated runs.

For RQ1, the full workflow showed mixed outcomes at the recommended budget of 50. Optimization error improved on 62 datasets and worsened on 58, while stability improved and worsened on 60 datasets each. Both metrics improved together on 50 datasets and deteriorated together on 48. These results show mixed outcomes across datasets and do not establish an overall advantage in optimization quality or its consistency.

For RQ2, CF generally preserved the reported outcomes and more often worsened than improved the remaining cases. CS produced broader changes and favorable improvement--deterioration margins at some budgets, particularly 100, but its advantages were not consistent across budgets or datasets.

For RQ3, the full workflow required 7.39--11.89 times EZR's aggregate runtime, with CF accounting for most of the additional computation. Applicability also differed by feature composition. At budget 50, CS improved optimization error on 84.2\% of entirely categorical datasets and 60.0\% of mixed datasets, compared with 15.8\% of entirely numeric datasets. This descriptive pattern identifies a direction for future research rather than a validated method-selection rule.

The contribution of this study is therefore a qualified negative result: the full causal-inspired workflow did not consistently outperform EZR, while the component analysis identified conditions under which CS warrants further evaluation. Future work should isolate the tree-building changes and test whether their benefits extend to structural stability and evolving software environments.

\bibliographystyle{IEEEtran}
\bibliography{references}

@article{agrawal2018wrong,
  title={What is wrong with topic modeling? And how to fix it using search-based software engineering},
  author={Agrawal, Amritanshu and Fu, Wei and Menzies, Tim},
  journal={Information and Software Technology},
  volume={98},
  pages={74--88},
  year={2018},
  publisher={Elsevier}
}

@article{menzies2012local,
  title={Local versus global lessons for defect prediction and effort estimation},
  author={Menzies, Tim and Butcher, Andrew and Cok, David and Marcus, Andrian and Layman, Lucas and Shull, Forrest and Turhan, Burak and Zimmermann, Thomas},
  journal={IEEE Transactions on software engineering},
  volume={39},
  number={6},
  pages={822--834},
  year={2012},
  publisher={IEEE}
}

@article{lee2024assessing,
  title={Assessing decision tree stability: a comprehensive method for generating a stable decision tree},
  author={Lee, Jeongeon and Sim, Min Kyu and Hong, Jung-Sik},
  journal={IEEE Access},
  volume={12},
  pages={90061--90072},
  year={2024},
  publisher={IEEE}
}

@article{canfora2015defect,
  title={Defect prediction as a multiobjective optimization problem},
  author={Canfora, Gerardo and Lucia, Andrea De and Penta, Massimiliano Di and Oliveto, Rocco and Panichella, Annibale and Panichella, Sebastiano},
  journal={Software Testing, Verification and Reliability},
  volume={25},
  number={4},
  pages={426--459},
  year={2015},
  publisher={Wiley Online Library}
}

@article{hulse2025shaky,
  title={Shaky structures: The wobbly world of causal graphs in software analytics},
  author={Hulse, Jeremy and Eisty, Nasir U and Menzies, Tim},
  journal={Empirical Software Engineering},
  volume={30},
  number={5},
  pages={142},
  year={2025},
  publisher={Springer}
}

@article{siebert2023applications,
  title={Applications of statistical causal inference in software engineering},
  author={Siebert, Julien},
  journal={Information and Software Technology},
  volume={159},
  pages={107198},
  year={2023},
  publisher={Elsevier}
}

@book{pearl2009causality,
  title={Causality},
  author={Pearl, Judea},
  year={2009},
  publisher={Cambridge university press}
}

@inproceedings{chadbourne2023applications,
  title={Applications of causality and causal inference in software engineering},
  author={Chadbourne, Patrick and Eisty, Nasir U},
  booktitle={2023 IEEE/ACIS 21st International Conference on Software Engineering Research, Management and Applications (SERA)},
  pages={47--52},
  year={2023},
  organization={IEEE}
}

@article{RAYEGAN2026112897,
    title = {Minimal data, maximum clarity: A heuristic for explaining optimization},
    journal = {Journal of Systems and Software},
    volume = {238},
    pages = {112897},
    year = {2026},
    issn = {0164-1212},
    doi = {10.1016/j.jss.2026.112897},
    url = {https://www.sciencedirect.com/science/article/pii/S0164121226001305},
    author = {Amirali Rayegan and Tim Menzies},
}

@inproceedings{menzies2026mootrepositorymultiobjectiveoptimization,
  title={MOOT: a Repository of Many Multi-Objective Optimization Tasks},
  author={ Menzies, Tim and Chen, Tao and Ye, Yulong and Ganguly, Kishan Kumar and Rayegan, Amirali and Srinivasan, Srinath and Lustosa, Andre},
  booktitle={2026 IEEE/ACM 23rd International Conference on Mining Software Repositories (MSR)},
  year={2026},
}

@misc{bertsimas2023improving,
  author        = {Dimitris Bertsimas and Vassilis {Digalakis Jr.}},
  title         = {Improving stability in decision tree models},
  year          = {2023},
  eprint        = {2305.17299},
  archivePrefix = {arXiv},
  primaryClass  = {stat.ML},
  url           = {https://arxiv.org/abs/2305.17299}
}

@article{bangash2020time,
  author    = {Bangash, Abdul Ali and Sahar, Hareem and Hindle, Abram and Ali, Karim},
  title     = {On the Time-Based Conclusion Stability of Cross-Project 
               Defect Prediction Models},
  journal   = {Empirical Software Engineering},
  volume    = {25},
  pages     = {5047--5083},
  year      = {2020},
  doi       = {10.1007/s10664-020-09878-9},
  publisher = {Springer}
}

@article{ganguly2026low,
  title={How low can you go? The data-light SE challenge},
  author={Ganguly, Kishan Kumar and Menzies, Tim},
  journal={Proceedings of the ACM on Software Engineering},
  volume={3},
  number={FSE},
  pages={4208--4230},
  year={2026},
  publisher={ACM, New York, NY, USA}
}

@article{massey1951kolmogorov,
  title={The Kolmogorov-Smirnov test for goodness of fit},
  author={Massey Jr, Frank J},
  journal={Journal of the American statistical Association},
  volume={46},
  number={253},
  pages={68--78},
  year={1951},
  publisher={Taylor \& Francis}
}

@book{pearl2018book,
author = {Pearl, Judea and Mackenzie, Dana},
title = {The Book of Why: The New Science of Cause and Effect},
year = {2018},
isbn = {046509760X},
publisher = {Basic Books, Inc.},
address = {USA},
edition = {1st},
}

@inproceedings{johnson2020causal,
  author    = {Brittany Johnson and Yuriy Brun and Alexandra Meliou},
  title     = {Causal Testing: Understanding Defects' Root Causes},
  booktitle = {Proceedings of the 42nd International Conference on 
               Software Engineering (ICSE)},
  year      = {2020},
  pages     = {87--99},
  doi       = {10.1145/3377811.3380377},
  publisher = {ACM}
}

@article{giamattei2024causal,
  author    = {Giamattei, Luca and Guerriero, Antonio and Pietrantuono, Roberto and Russo, Stefano},
  title     = {Causality-driven Testing of Autonomous Driving Systems},
  journal   = {ACM Transactions on Software Engineering and Methodology},
  year      = {2024},
  volume    = {33},
  number    = {3},
  pages     = {1--35},
  month     = {mar},
  publisher = {ACM},
  issn      = {1049-331X},
  note      = {Article 62}
}

@article{giamattei2025review,
  author    = {Giamattei, Luca and Guerriero, Antonio and Pietrantuono, Roberto and Russo, Stefano},
  title     = {Causal reasoning in Software Quality Assurance: A systematic review},
  journal   = {Information and Software Technology},
  year      = {2025},
  volume    = {178},
  pages     = {107599},
  doi       = {10.1016/j.infsof.2024.107599},
  issn      = {0950-5849},
  url       = {https://doi.org/10.1016/j.infsof.2024.107599}
}

@inproceedings{iqbal2022unicorn,
author = {Iqbal, Md Shahriar and Krishna, Rahul and Javidian, Mohammad Ali and Ray, Baishakhi and Jamshidi, Pooyan},
title = {Unicorn: Reasoning about configurable system performance through the lens of causality},
year = {2022},
isbn = {9781450391627},
publisher = {Association for Computing Machinery},
address = {New York, NY, USA},
url = {https://doi.org/10.1145/3492321.3519575},
doi = {10.1145/3492321.3519575},
pages = {199–217},
numpages = {19},
location = {Rennes, France},
series = {EuroSys '22}
}

@ARTICLE{palacio2024theory,
author={Nader Palacio, David and Velasco, Alejandro and Cooper, Nathan and Rodriguez, Alvaro and Moran, Kevin and Poshyvanyk, Denys},
journal={ IEEE Transactions on Software Engineering },
title={{ Toward a Theory of Causation for Interpreting Neural Code Models }},
year={2024},
volume={50},
number={05},
ISSN={1939-3520},
pages={1215-1243},
doi={10.1109/TSE.2024.3379943},
url = {https://doi.ieeecomputersociety.org/10.1109/TSE.2024.3379943},
publisher={IEEE Computer Society},
address={Los Alamitos, CA, USA},
month=may}

@inproceedings{Chen2026Promisetune,
  title={Promisetune: Unveiling causally promising and explainable configuration tuning},
  author={Chen, Pengzhou and Chen, Tao},
  booktitle={Proceedings of the 2026 IEEE/ACM 48th International Conference on Software Engineering},
  pages={14--26},
  year={2026}
}

@INPROCEEDINGS{sarro2023sbse,
  author={Sarro, Federica},
  booktitle={2023 IEEE 31st International Requirements Engineering Conference (RE)}, 
  title={Search-Based Software Engineering in the Era of Modern Software Systems}, 
  year={2023},
  volume={},
  number={},
  pages={3-5},
  doi={10.1109/RE57278.2023.00010}}

@article{li2020evaluate,
    author = {Li, Miqing and Chen, Tao and Yao, Xin},
    title = {How to Evaluate Solutions in Pareto-Based Search-Based Software Engineering: A Critical Review and Methodological Guidance},
    year = {2022},
    issue_date = {May 2022},
    publisher = {IEEE Press},
    volume = {48},
    number = {5},
    issn = {0098-5589},
    url = {https://doi.org/10.1109/TSE.2020.3036108},
    doi = {10.1109/TSE.2020.3036108},
    journal = {IEEE Trans. Softw. Eng.},
    month = may,
    pages = {1771–1799},
    numpages = {29}
}

@inproceedings{chen2018applications,
author = {Chen, Di and Fu, Wei and Krishna, Rahul and Menzies, Tim},
title = {Applications of psychological science for actionable analytics},
year = {2018},
isbn = {9781450355735},
publisher = {Association for Computing Machinery},
address = {New York, NY, USA},
url = {https://doi.org/10.1145/3236024.3236050},
doi = {10.1145/3236024.3236050},
pages = {456–467},
numpages = {12},
location = {Lake Buena Vista, FL, USA},
series = {ESEC/FSE 2018}
}

@ARTICLE{8469102,
  author={Nair, Vivek and Yu, Zhe and Menzies, Tim and Siegmund, Norbert and Apel, Sven},
  journal={IEEE Transactions on Software Engineering}, 
  title={Finding Faster Configurations Using FLASH}, 
  year={2020},
  volume={46},
  number={7},
  pages={794-811},
  doi={10.1109/TSE.2018.2870895}
  }

@article{breiman1996heuristics,
  title={Heuristics of Instability and Stabilization in Model Selection},
  author={Breiman, Leo},
  journal={The Annals of Statistics},
  volume={24},
  number={6},
  pages={2350--2383},
  year={1996},
  publisher={JSTOR}
}

@article{watanabe2023tree,
  title={Tree-structured parzen estimator: Understanding its algorithm components and their roles for better empirical performance},
  author={Watanabe, Shuhei},
  journal={arXiv preprint arXiv:2304.11127},
  year={2023}
}

@article{macbeth2011cliff,
  title={Cliff's Delta Calculator: A non-parametric effect size program for two groups of observations},
  author={Macbeth, Guillermo and Razumiejczyk, Eugenia and Ledesma, Rub{\'e}n Daniel},
  journal={Universitas Psychologica},
  volume={10},
  number={2},
  pages={545--555},
  year={2011},
  publisher={Pontificia Universidad Javeriana}
}

@article{sawilowsky2009new,
  title={New effect size rules of thumb},
  author={Sawilowsky, Shlomo S},
  journal={Journal of modern applied statistical methods},
  volume={8},
  number={2},
  pages={26},
  year={2009}
}

@article{rosenthal1994parametric,
  title={Parametric measures of effect size},
  author={Rosenthal, Robert and Cooper, Harris and Hedges, Larry and others},
  journal={The handbook of research synthesis},
  volume={621},
  number={2},
  pages={231--244},
  year={1994},
  publisher={New York}
}

@article{menzies2025case,
  title={The case for compact ai},
  author={Menzies, Tim},
  journal={Communications of the ACM},
  volume={68},
  number={8},
  pages={6--7},
  year={2025},
  publisher={ACM New York, NY, USA}
}

@inproceedings{abdellatif2015software,
  title={Software analytics to software practice: a systematic literature review},
  author={Abdellatif, Tamer Mohamed and Capretz, Luiz Fernando and Ho, Danny},
  booktitle={2015 IEEE/ACM 1st International Workshop on Big Data Software Engineering},
  pages={30--36},
  year={2015},
  organization={IEEE}
}

@article{rayegan2026can,
  title={Can Causality Cure Confusion Caused By Correlation (in Software Analytics)?},
  author={Rayegan, Amirali and Menzies, Tim},
  journal={arXiv preprint arXiv:2602.16091},
  year={2026}
}

@misc{menzies2026aieasylessonslearned,
      title={Can AI be Easy? Lessons Learned from the EZR.py Toolkit}, 
      author={Tim Menzies and Srinath Srinivasan},
      year={2026},
      eprint={2606.03640},
      archivePrefix={arXiv},
      primaryClass={cs.SE},
      url={https://arxiv.org/abs/2606.03640}, 
}

@inproceedings{xu2015hey,
  title={Hey, you have given me too many knobs!: Understanding and dealing with over-designed configuration in system software},
  author={Xu, Tianyin and Jin, Long and Fan, Xuepeng and Zhou, Yuanyuan and Pasupathy, Shankar and Talwadker, Rukma},
  booktitle={Proceedings of the 2015 10th Joint Meeting on Foundations of Software Engineering},
  pages={307--319},
  year={2015}
}

@article{kamei2012large,
	title        = {A large-scale empirical study of just-in-time quality assurance},
	author       = {Kamei, Yasutaka and Shihab, Emad and Adams, Bram and Hassan, Ahmed E and Mockus, Audris and Sinha, Anand and Ubayashi, Naoyasu},
	year         = 2013,
	journal      = {IEEE Trans. Softw. Eng.},
	publisher    = {IEEE},
	volume       = 39,
	number       = 6,
	pages        = {757--773}
}

@InProceedings{DBLP:conf/wosp/ValovPGFC17,
  Title                    = {Transferring Performance Prediction Models Across Different Hardware
 Platforms},
  Author                   = {Pavel Valov and
 Jean{-}Christophe Petkovich and
 Jianmei Guo and
 Sebastian Fischmeister and
 Krzysztof Czarnecki},
  Booktitle                = {Proc. of the 8th {ACM/SPEC} on Int. Conf. Perf.
 Eng.},
  Year                     = {2017},
  Pages                    = {39--50}
}

@inproceedings{quinlan1992learning,
  title={Learning with continuous classes},
  author={Quinlan, John R and others},
  booktitle={5th Australian joint conference on artificial intelligence},
  volume={92},
  pages={343--348},
  year={1992},
  organization={World Scientific}
}

@book{breiman1984classification,
  title={Classification and regression trees},
  author={Breiman, Leo and Friedman, Jerome and Stone, Charles J and Olshen, Richard A},
  year={1984},
  publisher={CRC press}
}

@article{kaltenecker2023performance,
  title={Performance evolution of configurable software systems: an empirical study},
  author={Kaltenecker, Christian and M{\"u}hlbauer, Stefan and Grebhahn, Alexander and Siegmund, Norbert and Apel, Sven},
  journal={Empirical Software Engineering},
  volume={28},
  number={6},
  pages={152},
  year={2023},
  publisher={Springer}
}

@article{peters2016causal,
  title={Causal inference by using invariant prediction: identification and confidence intervals},
  author={Peters, Jonas and B{\"u}hlmann, Peter and Meinshausen, Nicolai},
  journal={Journal of the Royal Statistical Society Series B: Statistical Methodology},
  volume={78},
  number={5},
  pages={947--1012},
  year={2016},
  publisher={Oxford University Press}
}

@article{pearl2018seven,
  title={Theoretical Impediments to Machine Learning With Seven Sparks from the Causal Revolution},
  author={Pearl, Judea},
  journal={arXiv preprint arXiv:1801.04016},
  year={2018},
  doi={10.48550/arXiv.1801.04016}
}

@article{granger1969investigating,
  title={Investigating causal relations by econometric models and cross-spectral methods},
  author={Granger, Clive WJ},
  journal={Econometrica},
  pages={424--438},
  year={1969}
}

@book{spirtes2000causation,
  title={Causation, Prediction, and Search},
  author={Spirtes, Peter and Glymour, Clark and Scheines, Richard},
  publisher={MIT Press},
  year={2000}
}

@inproceedings{clark2023metamorphic,
  author={Clark, Andrew G. and Foster, Michael and Walkinshaw, Neil and Hierons, Robert M.},
  booktitle={2023 IEEE Conference on Software Testing, Verification and Validation (ICST)},
  title={Metamorphic Testing with Causal Graphs},
  year={2023},
  pages={153--164},
  doi={10.1109/ICST57152.2023.00023}
}

@article{hu2013risk,
  title={Software project risk analysis using {Bayesian} networks with causality constraints},
  author={Hu, Yong and Zhang, Xiangzhou and Ngai, E.W.T. and Cai, Ruichu and Liu, Mei},
  journal={Decision Support Systems},
  volume={56},
  pages={439--449},
  year={2013},
  doi={10.1016/j.dss.2012.11.001}
}

@article{jaber2013traceability,
  author={Jaber, Khaled and Sharif, Bonita and Liu, Chang},
  journal={IEEE Access},
  title={A Study on the Effect of Traceability Links in Software Maintenance},
  year={2013},
  volume={1},
  pages={726--741},
  doi={10.1109/ACCESS.2013.2286822}
}

@inproceedings{rodriguez2023benchmarking,
  title={Benchmarking causal study to interpret large language models for source code},
  author={Rodriguez-Cardenas, Daniel and Palacio, David N and Khati, Dipin and Burke, Henry and Poshyvanyk, Denys},
  booktitle={2023 IEEE International Conference on Software Maintenance and Evolution (ICSME)},
  pages={329--334},
  year={2023},
  organization={IEEE}
}

@article{sharma2020dowhy,
  title={{DoWhy}: An End-to-End Library for Causal Inference},
  author={Sharma, Amit and Kiciman, Emre},
  journal={arXiv preprint arXiv:2011.04216},
  year={2020},
  doi={10.48550/arXiv.2011.04216}
}

@inproceedings{velasco2026eclair,
  title={ECLAIR: A Causally-Grounded AI Framework for Scientific Discovery in Empirical Software Engineering},
  author={Velasco, Alejandro and Rodriguez-Cardenas, Daniel and Khati, Dipin and Palacio, David N and Poshyvanyk, Denys},
  booktitle={Proceedings of the 41st IEEE/ACM International Conference on Automated Software Engineering},
  pages={4548--4553},
  year={2026}
}
\end{document}